\documentclass[journal,twoside,web]{ieeecolor}
\usepackage{jsen}
\usepackage{cite}
\usepackage{amsmath,amssymb,amsfonts}
\usepackage{algorithmic}
\usepackage{graphicx}
\usepackage{textcomp}
\usepackage{wrapfig}
\usepackage{mathtools}
\usepackage[caption=false,font=footnotesize]{subfig}

\def\BibTeX{{\rm B\kern-.05em{\sc i\kern-.025em b}\kern-.08em
    T\kern-.1667em\lower.7ex\hbox{E}\kern-.125emX}}
\definecolor{abstractbg}{rgb}{0.89804,0.94510,0.83137}
\begin{document}
\title{Comparing the Robustness to Parameter Mismatch of Infotaxis and MAP Search Strategies}
\author{Muhammad Mudassir Jawaid, John R. Buck, \IEEEmembership{Senior Member, IEEE} and Wu-Jung Lee
\thanks{Manuscript submitted July 30, 2026. This work was supported by the Office of Naval Research under Grant Nos. N00014-20-1-2709 and N00014-23-1-2065. Corresponding author: Muhammad Mudassir Jawaid (e-mail: mmudassir@umassd.edu). }
\thanks{Muhammad Mudassir Jawaid is with the Department of Electrical and Computer Engineering, University of Massachusetts Dartmouth, North Dartmouth, MA 02747 USA (e-mail: mmudassir@umassd.edu).}
\thanks{John R. Buck is with the Department of Electrical and Computer Engineering, University of Massachusetts Dartmouth, North Dartmouth, MA 02747 USA (e-mail: jbuck@umassd.edu).}
\thanks{Wu-Jung Lee is with the Applied Physics Laboratory, University of Washington, Seattle, WA 98105 USA (e-mail: leewj@uw.edu).}}


\IEEEtitleabstractindextext{%
\fcolorbox{abstractbg}{abstractbg}{%
\begin{minipage}{\textwidth}%
\begin{wrapfigure}[16]{r}{2.5in}%
\includegraphics[width=2.3in]{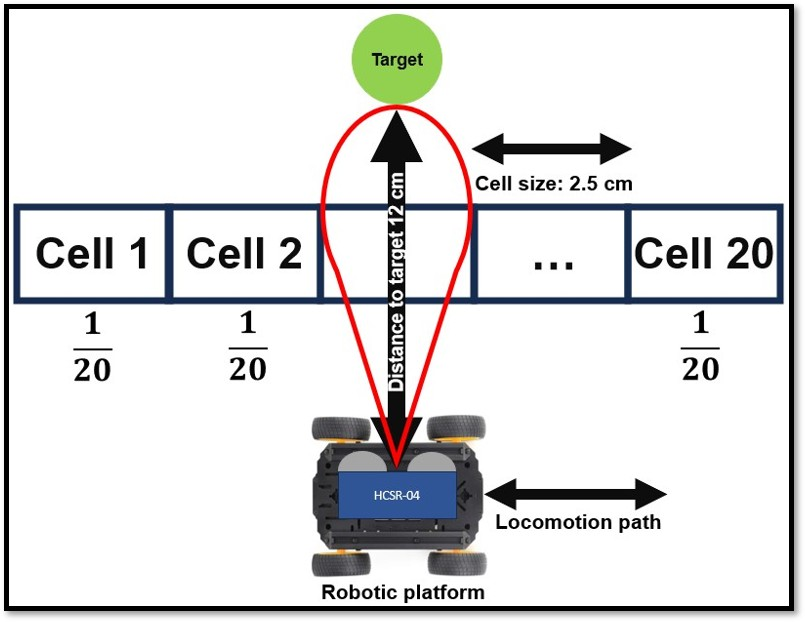}%
\end{wrapfigure}%
\begin{abstract}
This paper investigates the robustness of the Maximum A Posteriori (MAP) and Infotaxis search strategies under parameter mismatch in a one-dimensional (1D) single-cell beam search problem. The performance of both approaches is evaluated for detection probabilities of $P_D = 0.7$ and $P_D = 0.9$, while the estimated detection probability $\hat{P}_D$ is varied by $\pm5\%$ and $\pm10\%$ to simulate modeling uncertainty. Robustness is assessed through 10,000 Monte Carlo simulations for each test condition and validated using experimental measurements obtained from a robotic ultrasonic sensing platform. Performance is quantified in terms of head-to-head winning frequency and average search iterations. The results demonstrate that both MAP and Infotaxis maintain stable performance despite moderate parameter mismatch, with only negligible differences in search efficiency across all scenarios. Since both methods exhibit comparable robustness and localization accuracy, MAP is the preferred strategy because it achieves similar performance while requiring significantly lower computational complexity, making it more suitable for real-time robotic search and localization applications.

\end{abstract}

\end{minipage}}}

\maketitle

\section{Introduction}
\label{sec:introduction}
\par Target search strategies (TSS) are essential in autonomous systems, enabling them to locate objects efficiently in complex environments. These strategies are used across diverse domains—from delivery drones navigating urban spaces \cite{b1} to unmanned underwater vehicles (UUVs) conducting mine countermeasures \cite{b2}. 
In these varied applications, search strategies must operate under challenging conditions such as rough terrain, limited visibility, and hardware constraints. Despite sharing the common goal of locating a target, different strategies vary significantly in their effectiveness due to the way they balance exploration and exploitation \cite{b3}. Exploration involves thoroughly investigating the environment \cite{b4}, often at the cost of speed, to ensure all potential locations are considered. Exploitation, on the other hand, focuses on using current knowledge to prioritize areas with the highest probability of containing the target—even if that belief may be uncertain or outdated. For example, Exhaustive Search is a purely explorative strategy that searches each cell sequentially, much like scanning a bookshelf, regardless of any prior information or measurements. In contrast, the Maximum A Posteriori (MAP) strategy directs movement toward the location with the highest current belief, focusing solely on exploitation by continually favoring areas with the highest posterior probability of containing the target \cite{b5}. 

\par \cite{b6} originally introduced Infotaxis as a passive sensing strategy inspired by moth odor tracking. Infotaxis maximizes mutual information by choosing measurements to minimize the expected uncertainty in the target’s location. As a result, Infotaxis balances the exploration of its environment to gain new information with the exploitation of existing information. Previous research by Vergassola has demonstrated the effectiveness of infotaxis in odor source localization through simulations and controlled experiments. \cite{b7} focused on dense odor plumes and relatively small search areas, extending infotaxis to dilute conditions and larger environments. Their results highlighted the robustness of infotaxis in handling real-world complexities, such as unpredictable wind patterns and inaccuracies in environmental modeling. \cite{b8} first extended infotaxis from passive sensing of odors to active remote sensing in sonar on a 2D grid, while revising the measurement model to include both missed detections and false alarms. \cite{b9} implemented the active sensing approach on a robot using an ultrasonic sensor for a one-dimensional (1D) search. These active sensing studies assumed the estimated probability of detection ($\hat{P}_D$) and the estimated probability of false alarm ($\hat{P}_{FA}$) used in the BUF were equal to the actual probability of detection ($P_D$) and the actual probability of false alarm ($P_{FA}$) observed from sensor measurements, i.e., $\hat{P}_D = P_D$ and $\hat{P}_{FA} = P_{FA}$. 

\par In real-world scenarios, maintaining accurate detection parameters is rarely feasible due to sensor drift, environmental variability, calibration inaccuracies, and hardware limitations \cite{b10}. These discrepancies introduce parameter mismatch, where \(\hat{P}_D \neq P_D\) and \(\hat{P}_{FA} \neq P_{FA}\), potentially compromising the robustness and effectiveness of the search strategy. This parameter mismatch highlights a critical knowledge gap, as it remains unclear how sensitive MAP and infotaxis are to such discrepancies—and whether one is inherently more robust than the other under imperfect calibration.  \cite{b11} compared the impact of mismatch on Infotaxis and MAP searches in simulations.   This letter extends Lee \textit{et al.}'s investigations by assessing the robustness of MAP and Infotaxis search strategies to parameter mismatch in robot experiments as well as simulations.  We evaluate how mismatches of \(\pm5\%\) and \(\pm10\%\) between the estimated probability of detection (\(\hat{P}_D\)) and the actual probability of detection (\(P_D\)) impact search performance for both infotaxis and AP searches.  This provides practical insights into the robustness of each search strategy in autonomous search experiments.

\section{Search Process Overview}
\par The target search framework is characterized by three key variables that define the probabilistic structure of the process. Specifically, $A \in \{1, \dots, M\}$ denotes the true target location among a set of $M$ possible cells. $B_n \in \{1, \dots, M\}$ denotes the cell that is measured, where the subscript $n$ represents the iteration. The binary random variable ($X_n$) indicates the detection outcome at iteration $n$ in the measured cell ($B_n$), where $X_n = 1$ denotes a detection and $X_n = 0$ denotes no detection.

\par
\begin{figure}[!t]
\centerline{\includegraphics[width=\columnwidth]{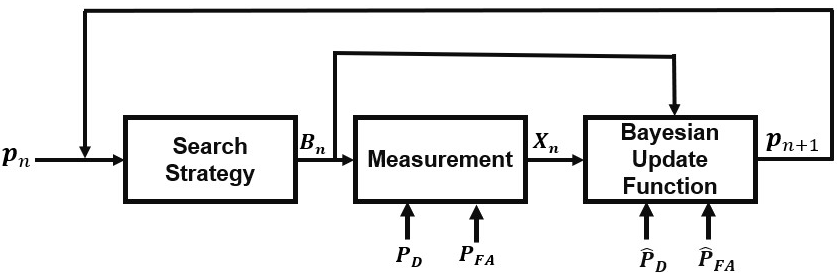}}
\caption{Block diagram showing the recursive loop between the search strategy, measurement process, and BUF, incorporating estimated and actual parameters.}
\label{fig1}
\end{figure}

 The target search process follows an iterative structure comprising three core components: search strategy, measurement, and Bayesian update function (BUF), which are executed sequentially at each iteration n, as illustrated in Fig.~\ref{fig1}. At each iteration n, the search strategy block selects the next cell ($B_n$) for the measurement ($X_n$) based on the current state vector (${\bf p}_n$). Once a cell is selected, a measurement is performed based on the actual sensor parameters: the actual probability of detection, ($P_D$), and the actual probability of false alarm, ($P_{FA}$). This measurement results in detection ($X_n = 1$) or no detection ($X_n = 0$) at iteration $n$, depending on the true target presence and the sensor's probabilistic behavior. The BUF then incorporates the measurement result ($X_n$) along with the estimated parameters: the estimated probability of detection ($\hat{P}_{D}$) and the estimated probability of false alarm ($\hat{P}_{FA}$) to update the current state vector (${\bf p}_n$), producing a revised state vector (${\bf p}_{n+1}$) for the next iteration. The formulation used to update the state vector in the BUF is provided in the Appendix~\ref{app:bayesian}. After the current state vector has been updated (${\bf p}_{n+1}$), a decision is made to continue searching or terminate. This decision is typically based on a threshold value ($\tau$) for the conditional entropy of the target location (A), after knowing the location of the search ($B_n$) and the measurement ($X_n$). If the conditional entropy falls below the desired conditional entropy threshold ($\tau_d$), the search is concluded, implying that the target is considered found. Otherwise, the process iterates by selecting a new cell for measurement and repeating the update cycle.

\par The iterative process described above begins with a prior belief about the target's location (A). Since no information is available initially, the search assumes that the target is equally likely to be in any of the \( M \) cells. This belief is represented by the initial state vector (${\bf p}_0$), a probability mass function (PMF) of target's location (A), with dimension \( M \times 1 \). As the search progresses, the state vector is iteratively updated to incorporate new measurement outcomes.

\par The selection of the next measurement location at each iteration $n$ is governed by the chosen search strategy—either MAP or Infotaxis—each of which chooses a different optimization criteria to apply to the state vector (${\bf p}_n$). The MAP search strategy~\cite{b5}, as defined in Equation~\eqref{eq:MAP}, selects the cell with the highest posterior probability—exploiting the current state vector (${\bf p}_n$) to guide the searcher to the most probable target location (A) conditioned on previous measurements ($X_{1:n-1}$) and previous search locations ($B_{1:n-1}$).

\begin{equation}
B_{\text{MAP},n} \;=\; \operatorname*{arg~max}_{A \in \{1, \dots, M\}} \;  P\!\left(A \mid X_{1:n-1},~ B_{1:n-1}\right)
\label{eq:MAP}
\end{equation}

\par Unlike MAP, Infotaxis prioritizes information gathering by actively selecting measurements that are expected to reduce uncertainty about the target’s location~\cite{b6}. Infotaxis achieves this by selecting measurement locations that maximize the expected mutual information gain, as defined in Equation \eqref{eq:I1}, while minimizing the expected conditional entropy of the target's location (A), conditioned on previous measurements ($X_{1:n-1}$), previous search locations ($B_{1:n-1}$), and the current search location ($B_n$).

\begin{equation}
B_{\text{INFO},n} = \operatorname*{arg~max}_{A \in \{1, \dots, M\}} \; \mathbb{E} \left[ I\!\left( A ; X_{1:n-1}, B_{1:n-1}, B_{n} \right) \right]
\label{eq:I1}
\end{equation}

 \par The expected mutual information gain, Equation \eqref{eq:IG} represents the reduction in expected conditional entropy about the target's location (A) after conducting a measurement in a specific cell. To estimate the information gain, Infotaxis utilizes $\hat{P}_D$, and $\hat{P}_{FA}$.  Infotaxis determines the next measurement cell, $B_n$, by maximizing the expected mutual information, $\mathbb{E} \left[ I\!\left( A ; X_{1:n-1}, B_{1:n-1}, B_{n} \right) \right]$. Given that the prior entropy term $H(A)$ in Equation \eqref{eq:IG} is constant across potential measurement cells, the optimization problem reduces to minimizing the expected conditional entropy, $\mathbb{E} \left[ H\!\left( A \mid X_{1:n-1}, B_{1:n-1}, B_{n} \right) \right]$, within Equation \eqref{eq:IG}. The detailed formulation of the expected conditional entropy term $\mathbb{E} \left[ H\!\left( A \mid X_{1:n-1}, B_{1:n-1}, B_{n} \right) \right]$ is provided in the Appendix~\ref{Infotaxis}.

\begin{equation}
\begin{aligned}
\mathbb{E}[I(A;X_{1:n-1},B_{1:n-1},B_n)] = 
 H(A)- \\\mathbb{E}[H(A|X_{1:n-1},B_{1:n-1},B_n)]
\end{aligned}
\label{eq:IG}
\end{equation}

\par During the search process, multiple cells may exhibit identical maximum posterior probabilities, $P(A \mid X_{1:n-1},\allowbreak B_{1:n-1})$
, or minimum expected conditional entropy values, $\mathbb{E} \left[ H\!\left( A \mid X_{1:n-1}, B_{1:n-1}, B_{n} \right) \right]$, resulting in ties for the optimal search location that require resolution. Although both MAP and Infotaxis rely on the same state vector (${\bf p}_n$), the two strategies differ significantly in how they process the state vector. MAP works directly with the state vector, which updates with simple arithmetic that does not suffer from round-off errors, preserving ties among cells. In contrast, Infotaxis introduces additional computational complexity by evaluating the expected conditional entropy for each candidate cell through two Bayesian updates, one for detection and one for no detection, followed by computation of the resulting posterior entropies using logarithmic functions and a weighted average based on the probability of each measurement outcome. Due to this complexity, particularly the use of logarithmic operations and very small probabilities, the entropy computations become highly sensitive to floating-point rounding errors--especially when values across candidate cells are nearly indistinguishable. As a result, floating-point round off errors introduce noise into the expected conditional entropy values, causing cells that are theoretically tied to appear slightly different numerically--and these near-ties were not explicitly addressed in earlier implementations.

\par Some earlier implementations~\cite{b9,b12} did not address these numerical issues directly, so MAP and Infotaxis resolved ties with different behavior. MAP resolved the ties using the default behavior of the \texttt{argmax} implementation in \textsc{MATLAB}, choosing the first cell in the state vector among those tied with the equal maximum probability. In contrast, the noise introduced by round-off errors in entropy computations means that Infotaxis effectively decided ties randomly among the tied cells. Both approaches are less efficient that instructing the search algorithm to choose the cell among the tied cells that is closest to the current robot position. This minimizes the movement required when equally promising cells exist. Recognizing the possibility of numerical errors, Infotaxis considers cells tied when the conditional entropies are with a tolerance of $\epsilon = 10^{-10}$. To mirror this, MAP has also been modified to incorporate the same tolerance, aligning its tie-resolution logic with Infotaxis. This consistent approach to resolving ties allows a more equitable comparison of the search algorithms’ performances. 

\par In addition to tie-handling inconsistencies, both MAP and Infotaxis shared a related limitation in earlier implementations~\cite{b9,b12} when no detection occurred across the entire search space. Specifically, if the robot completed measurements across all $M$ cells without detecting the target or receiving false alarms, the BUF produced a state vector that reverted to the initial prior ${\bf p}_0$. As a result, the robot resumed its search from the first cell, rather than proceeding from its current location—thereby introducing unnecessary traversal and delaying progress in the subsequent search cycle. To improve search continuity and eliminate redundant traversal, the updated implementation introduces a second refinement: if the state vector is uniform in probability, rather than restarting the search from the first cell, the robot now resumes from its current location. This change preserves spatial continuity, avoids unnecessary backtracking, and enhances overall search efficiency.

\par Beyond the numerical tie handling discussed above, MAP and Infotaxis differ markedly in computational requirements. Per iteration $n$, MAP selects the next cell with a single scan of the state vector $\mathbf{p}_n$ that requires $M-1$ comparisons. Infotaxis, in contrast, evaluates all $M$ cells; the selection step roughly executes $2M$ hypothetical BUF evaluations and $2M$ entropy computations followed by $M-1$ comparisons of the resulting expected entropies. As a result, Infotaxis has higher computational requirements per iteration than MAP.

\par While the search framework described above assumes consistent sensor parameters across both the measurement and the Bayesian update function (BUF), such alignment is rarely achieved in practice. The differences between the estimated parameters ($\hat{P}_D$, $\hat{P}_{FA}$) used in the BUF and the actual parameters ($P_D$, $P_{FA}$) observed during measurement define a condition known as parameter mismatch. This mismatch can distort the state vector ($\mathbf{p}_n$), potentially misguiding the search strategy and prolonging the search process. In this paper, we investigate how such mismatches influence the robustness and effectiveness of MAP and Infotaxis strategies under more realistic operating conditions.

\section{Methods}

\par
\begin{figure}[!t]
\centerline{\includegraphics[width=\columnwidth]{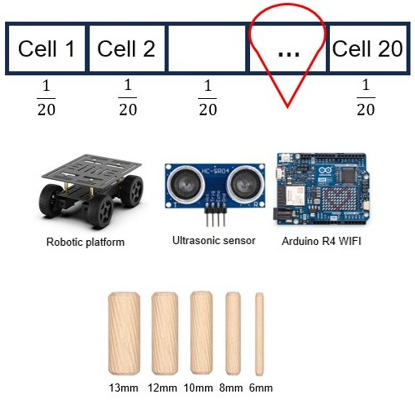}}
\caption{Experimental setup and one-dimensional search space. Each of the $20$ cells represents a possible target location with an initial uniform probability of $1/20$. Also shown are the components used in the physical experiment: the robotic platform, ultrasonic sensor, Arduino controller, and multiple target objects of varying sizes.}
\label{fig2}
\end{figure}

 To implement the MAP and Infotaxis search strategies in both simulation and physical experiments, the search was carried out in a discrete one-dimensional (1D) search space consisting of $M=20$ equal sized cells, each representing a potential target location (A). The cell width was empirically determined from the estimated beamwidth of the ultrasonic sensor, ensuring that each measurement ($X_n$) is confined to approximately one cell. This setup is illustrated in Fig.~\ref{fig2}, which also highlights the components used in the physical experiment, including the robotic platform, ultrasonic sensor, Arduino controller, and various target objects.

\par While the overall structure of the search process remained consistent between simulations and physical experiments, the key difference lay in how measurements ($X_n$) were obtained. In both settings, the BUF and the search strategy blocks operate identically. In simulations, sensor measurements $X_n$ were sampled from a Bernoulli distribution with a parameter that depended on whether the measured cell contained the target: if the target was present, $P_D$ was used; otherwise, $P_{FA}$ was applied. This approach captured both true detections and false alarms, providing a realistic model of measurement uncertainty. In physical experiments, real-time measurements were obtained using the HC-SR04~\cite{b13} ultrasonic sensor.

\par Prior to the physical experiments, we estimated the beamwidth of the HC-SR04 and used this value to set the cell dimensions so that each measurement covered a single cell. For this purpose, a 13~cm tall, 2~cm wide target was placed 13~cm in front of the sensor and was gradually moved sideways until detection ceased. The cutoff occurred at 2.2~cm from the center on each side, resulting in a total beamwidth of 4.4~cm. The corresponding beamwidth angle was calculated to be approximately $18.7^\circ$. Although the datasheet specified a nominal beamwidth of $30^\circ$, this narrower empirical value was attributed to variations in internal circuitry~\cite{b14}.

\par Following the beamwidth characterization, a series of physical experiments were carried out to calibrate the actual probability of detection ($P_D$). The sensor was mounted on a rectangular platform placed 9~cm above the reference ground level. Cylindrical wooden dowels of varying diameters were used as targets to assess sensor detection limitations. The curved geometry of the dowels scatters the signal in multiple directions, with less energy returned to the sensor than a flat surface would. This reduces the probability of detection~\cite{b15}. To estimate $P_D$, each target was placed 13~cm from the HC-SR04 ultrasonic sensor in three orientations: centered between the transmitter (TX) and receiver (RX), aligned with the TX, and aligned with the RX. For each orientation, 300 measurements were recorded and the $P_D$ was computed. Varying the dowel diameter resulted in different detection probabilities: $P_D = 0.70$ for a 10~mm dowel, $P_D = 0.85$ for an 11~mm dowel, and $P_D = 0.90$ for a 13~mm dowel. In particular, smaller dowels of 8~mm and 6~mm diameter were never detected in any orientation tested, resulting in $P_D = 0$. Consequently, the 13~mm ($P_D=0.90$) and 10~mm ($P_D=0.70$) dowels were selected as the high and low detection cases for physical experiments. These empirically measured probabilities were then used to parameterize $P_D$ in the simulations, ensuring correspondence between the experiment and the simulation. As HC-SR04 modules were found to vary slightly in detection performance between different manufacturers, all experiments were carried out using the same sensor to ensure consistency in detection behavior.

\par Building on the detection performance of the calibrated sensor, the HC-SR04 ultrasonic module was mounted on the mobile robot at the same height (9~cm above the reference ground level) as during the $P_D$ trials. This configuration enabled the deployment of a closed-loop search system in which two core components were essential: a sensor for target detection and a mobile platform to perform the search. However, effective communication between these components and with the computation platform is also critical to coordinated operation. In this setup, a laptop running \textsc{MATLAB} and an Arduino UNO R4 Wi\mbox{-}Fi microcontroller served as the intermediary interface. During the physical implementation, the search loop proceeded as follows: In iteration ($n$), the chosen search strategy (MAP or Infotaxis), implemented in \textsc{MATLAB}, selected the next cell $B_n$ from the current state vector $\mathbf{p}_n$. \textsc{MATLAB} then sent a motion command to the Arduino board over Wi\mbox{-}Fi (TCP/IP protocol)~\cite{b16}. After the robot reached $B_n$, the Arduino triggered the HC-SR04 to acquire a measurement. The sensor response was governed by the actual parameters: a detection occurred with $P_D$ if the target was in $B_n$, and with $P_{FA}$ otherwise. The Arduino then returned the binary result $X_n\in{[0,1]}$ (1 = detection, 0 = no detection) to \textsc{MATLAB} over the same Wi\mbox{-}Fi link. Upon receipt, BUF incorporated $X_n$ together with $(\hat{P}_D,\hat{P}_{FA})$ to produce the revised state vector $\mathbf{p}_{n+1}$, after which the search strategy selected the next measurement location $B_{n+1}$. This process was repeated until the conditional entropy fell below the predefined threshold $\tau_d$, at which point the target was declared found. A demonstration video of the experimental setup is provided in the supplementary material (Video~S1).

\par For the Monte Carlo simulations, performance was assessed using two key metrics: (1) a head-to-head competition to see which search algorithm finished first in each Monte Carlo trial, yielding win percentage for each search algorithm, and (2) the average number of iterations required to locate the target, referred to as average search length. These complementary metrics quantify both the competitive performance between strategies and overall efficiency of the search process. By analyzing both, we provide a comprehensive assessment of how each strategy performs under varying levels of parameter mismatch, including both under- and overestimation of the sensor detection probability.

\par To investigate the impact of parameter mismatch on MAP and Infotaxis search strategies, we evaluated their robustness by introducing discrepancies between the parameters used in the BUF and the sensor calibrations, such that $\hat{P}_D \neq P_D$. Two detection probability cases were used: $P_D = 0.7$ (low detection) and $P_D = 0.9$ (high detection). For both cases, $\hat{P}_D$ used in the BUF was systematically varied by $\pm5\%$ and $\pm10\%$ around $P_D$ to simulate the parameter mismatch conditions. In this context, a positive mismatch (i.e., $\hat{P}_D > P_D$) represents a scenario where the estimator assumes better detection performance than the sensor actually provides. In contrast, a negative mismatch (i.e., $\hat{P}_D < P_D$) occurs when the estimator assumes poorer sensor performance than it actually provides. The zero-mismatch case ($\hat{P}_D = P_D$) reflects ideal calibration conditions, where the estimator's assumptions are perfectly aligned with the actual sensor behavior. The false alarm probabilities $P_{FA}$ and $\hat{P}_{FA}$ were fixed at 0.1. Each condition was evaluated over 10{,}000 Monte Carlo trials under ideal and mismatched parameter conditions. To ensure fairness in all trials, the target locations were cycled sequentially through all 20 cells.

\par To validate the simulation findings in real-world conditions, we performed a series of physical experiments using the same parameter mismatch settings. These experiments only compared the average search length, since there were not enough trials to meaningfully evaluate competitive performance. Unlike simulations, where 10{,}000 Monte Carlo trials enabled a meaningful comparison of head-to-head success rates, physical experiments were limited to only 10 trials per condition, which made the head-to-head metric unreliable. The experiments were carried out in two empirically estimated $P_D$ cases of the HC-SR04: $P_D = 0.7$ (low detection) and $P_D = 0.9$ (high detection). For each case, performance was evaluated under ideal calibration conditions ($\hat{P}_D = P_D$) and under a +10\% mismatch where the estimator overestimates the actual sensor behavior (i.e., $\hat{P}_D = 0.77$ and $0.99$ for $P_D = 0.7$ and $0.9$, respectively). In all trials, $\hat{P}_{FA}$ was set at 0.01, and $P_{FA} = 0$. The target was placed at location $A = 18$ in every trial. For all experiments, the robot is initialized at the first cell ($B_{0}=1$) in the linear search space and travels forward or backward along the line as needed to reach the designated measurement location ($B_n$) at each iteration.

\section{Results and Discussions}

\par
\begin{figure}[!t]
\centering

\subfloat[]{%
\includegraphics[width=\columnwidth]{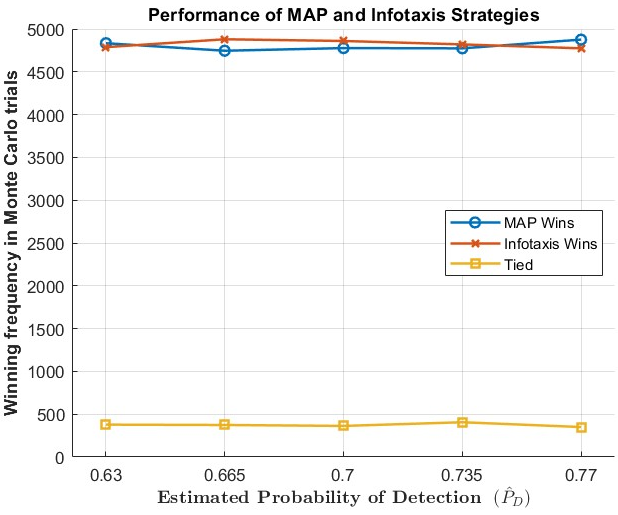}}

\vspace{2mm}

\subfloat[]{%
\includegraphics[width=\columnwidth]{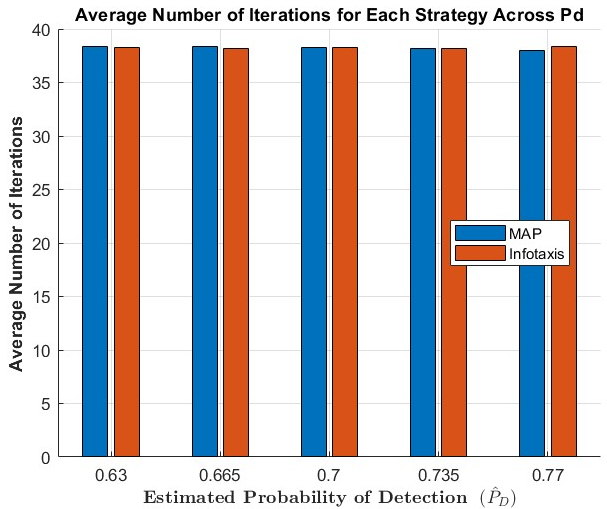}}

\caption{Comparison between MAP and Infotaxis search strategies for the low detection probability case ($P_D = 0.7$) with $\hat{P}_D$ varied by $\pm5\%$ and $\pm10\%$. Subplots (\textbf{a}) and (\textbf{b}) show the winning frequency and average number of iterations, respectively. Each result is based on 10{,}000 Monte Carlo trials, where the target location ($A$) was assigned sequentially across the 20-cell search space to ensure uniform coverage, with $\hat{P}_{FA}=P_{FA}=0.1$ fixed throughout the simulations.}
\label{fig:3}
\end{figure}

 Fig.~\ref{fig:3} presents the Monte Carlo simulation results for the low detection probability case with $P_D = 0.7$, where the estimated detection probability $\hat{P}_D$ is varied by $\pm5\%$ and $\pm10\%$. Fig.~\ref{fig:3}(a) shows the winning frequency of MAP and Infotaxis. The winning frequencies remain nearly identical across all tested values of $\hat{P}_D$, including the no-mismatch condition ($\hat{P}_D=P_D=0.7$). Both strategies achieve approximately 5000 wins out of 10,000 trials, with no significant deviation as the parameter mismatch increases. The number of tied outcomes, where both strategies require the same number of search steps, remains low (approximately 400 across all cases), indicating consistent performance separation. These results demonstrate that both MAP and Infotaxis are robust to sensor miscalibration within $\pm10\%$, with neither strategy exhibiting a consistent advantage.

Fig.~\ref{fig:3}(b) presents the average search length for both strategies under the same mismatch conditions. The average number of iterations remains tightly clustered between 37 and 38 for both MAP and Infotaxis, indicating that parameter mismatch has a negligible effect on search efficiency under the low detection probability scenario.

\par
\begin{figure}[!t]
\centering

\subfloat[]{%
\includegraphics[width=\columnwidth]{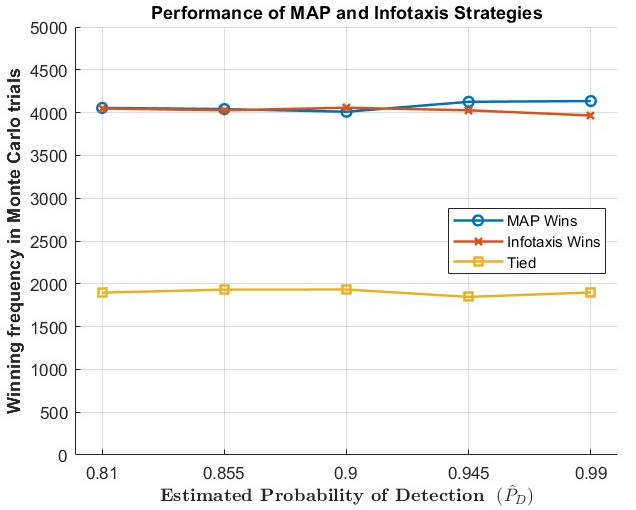}}

\vspace{2mm}

\subfloat[]{%
\includegraphics[width=\columnwidth]{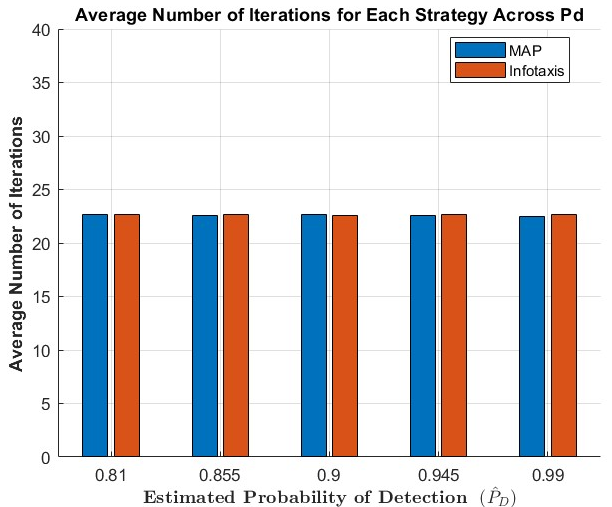}}

\caption{Comparison between MAP and Infotaxis search strategies for the high detection probability case ($P_D = 0.9$) with $\hat{P}_D$ varied by $\pm5\%$ and $\pm10\%$. Subplots (\textbf{a}) and (\textbf{b}) show the winning frequency and average number of iterations, respectively. Each result is based on 10{,}000 Monte Carlo trials, where the target location ($A$) was assigned sequentially across the 20-cell search space to ensure uniform coverage, with $\hat{P}_{FA}=P_{FA}=0.1$ fixed throughout the simulations.}
\label{fig:4}
\end{figure}

 Fig.~\ref{fig:4} presents the Monte Carlo simulation results for the high detection probability case with $P_D = 0.9$, where $\hat{P}_D$ is again varied by $\pm5\%$ and $\pm10\%$. As shown in Fig.~\ref{fig:4}(a), the winning frequencies of MAP and Infotaxis remain closely matched across all mismatch levels, with both strategies achieving nearly equal numbers of wins over 10,000 trials. Compared with the $P_D=0.7$ case, the number of tied outcomes increases to approximately 1900, reflecting the higher detection reliability and the resulting similarity in search behavior between the two strategies.

Fig.~\ref{fig:4}(b) shows the average search length for both methods. The average number of iterations remains highly consistent across all values of $\hat{P}_D$, ranging from approximately 22 to 23 iterations, which is substantially lower than in the $P_D=0.7$ case. No clear performance advantage is observed for either strategy. The stability of both the winning frequency and the average search length demonstrates that MAP and Infotaxis remain robust to moderate parameter mismatch, even under high detection probability conditions.

\begin{figure}[!t]
\centering

\subfloat[]{%
\includegraphics[width=\columnwidth]{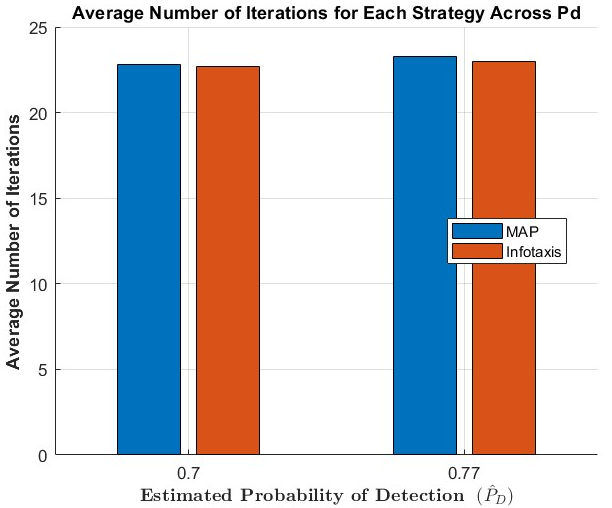}}

\vspace{2mm}

\subfloat[]{%
\includegraphics[width=\columnwidth]{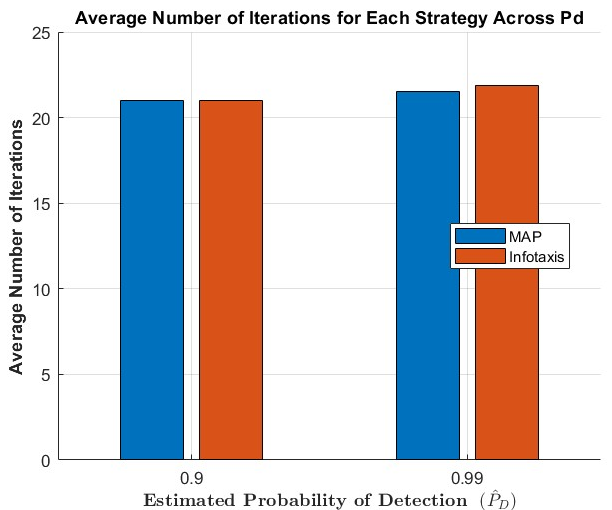}}

\caption{Comparison of average iteration counts for MAP and Infotaxis search strategies based on physical experiments under two detection conditions: $P_D = 0.7$ and $P_D = 0.9$. For each case, results are shown for both ideal calibration ($\hat{P}_D = P_D$) and a +10\% overestimation in BUF ($\hat{P}_D = 0.77$ or 0.99). The $\hat{P}_{FA}$ was fixed at 0.01, and no actual false alarms occurred. The target was placed at location $A = 18$ across the 20-cell search space for all 10 trials.}
\label{fig:5}
\end{figure}

\par Fig.~\ref{fig:5} presents the results of physical experiments comparing the performance of MAP and Infotaxis search strategies. As shown in Fig.~\ref{fig:5}(a), for the low detection probability case with $P_D = 0.7$, the performance of MAP and Infotaxis remains nearly identical under ideal and mismatch conditions. In the ideal scenario where the estimated and actual values match ($\hat{P}_D = P_D = 0.7$), both strategies converge on the target in approximately 22 iterations on average. When a +10\% mismatch is introduced by increasing the estimator’s detection probability to $\hat{P}_D = 0.77$ while keeping the actual $P_D = 0.7$, the average number of iterations remains unchanged for both strategies. This indicates that even with an overconfident estimator that assumes better sensor performance than actually available, the overall search efficiency is not adversely affected.

\par In high detection probability case with $P_D = 0.9$, illustrated in Fig.~\ref{fig:5}(b), both search strategies again exhibit stable performance. Under ideal calibration conditions ($\hat{P}_D = P_D = 0.9$), MAP and Infotaxis each require approximately 21 iterations on average to locate the target. When a +10\% mismatch is introduced ($\hat{P}_D = 0.99$, $P_D = 0.9$), this performance remains consistent, with no significant difference between the strategies. These findings confirm that moderate overestimation of sensor capability does not degrade search efficiency, confirming the comparable effectiveness of MAP and Infotaxis under ideal and mismatched conditions.

\section{Conclusion}
This study compared the robustness of two search strategies, MAP and Infotaxis, in a one-dimensional (1D) search space using a narrow beam calibrated ultrasonic sensor, where each measurement covers only a single cell. Under these conditions, 10{,}000 Monte Carlo simulations were performed on two actual detection probabilities ($P_D = 0.7$ and $P_D = 0.9$), with the estimated detection probability ($\hat{P}_D$) varied by $\pm5\%$ and $\pm10\%$ to simulate the parameter mismatch between the BUF and actual sensor measurements. Both MAP and Infotaxis exhibited stable performance across mismatch in terms of winning frequency and average number of iterations, with no significant degradation observed under either over- or underestimation of sensor capability. Experimental trials reinforced these simulation results. For each $P_D$, the experimental performance remained consistent when the transition from ideal calibration ($\hat{P}_D = P_D$) to a +10\% mismatch condition ($\hat{P}_D > P_D$). Neither strategy showed a significant increase in search time, even when the estimator overestimated the detection capability. In all test cases, the difference in the average search length between MAP and Infotaxis was negligible, confirming that both strategies are comparable in efficiency and robustness in locating the target for this simple 1D search model with a beam covering only a single cell. However, given the equal performance of the two search strategies, MAP is particularly well suited for a simple search of this form due to its much lower computational requirements.

\appendices
\section*{Acknowledgment}

The authors would like to acknowledge the Signal Processing Group for their valuable collaboration, insightful feedback, and continuous support throughout this research. The authors also acknowledge the Department of Electrical and Computer Engineering at the University of Massachusetts Dartmouth for providing the academic environment and research resources that made this work possible. This research was supported in part by the Office of Naval Research (ONR) through the Multidisciplinary University Research Initiative (MURI) under Grants N00014-20-1-2709 and N00014-23-1-2065.

\section{Bayesian Update Function}\label{app:bayesian}

\par This section presents the mathematical formulation of the Bayesian update function (BUF). The BUF updates the state vector ${\bf p}_n$ into ${\bf p}_{n+1}$ at each iteration, depending on the search location $B_n$, the detection result $X_n$, and the estimated sensor parameters $\hat P_D$ and $\hat P_{FA}$. The update rules are summarized in two equations, \eqref{eq:Q1Q2_combined} and \eqref{eq:Q3Q4_combined}. When a detection ($X_n = 1$) is observed at iteration $n$ , Equation~\eqref{eq:Q1Q2_combined} applies for $m=1,\dots,M$; the first branch updates the probability of the measured cell ($B_n = m$), while the second branch updates the probabilities of all remaining unmeasured cells ($B_n \ne m$). In contrast, when no detection ($X_n = 0$) is observed at iteration $n$ , Equation~\eqref{eq:Q3Q4_combined} applies for $m=1,\dots,M$; its first branch updates the measured cell ($B_n = m$), while the second branch updates the remaining unmeasured cells ($B_n \ne m$). Together, these four branches represent the complete BUF.

\begin{equation}
P[A=m]=
\begin{cases}
\displaystyle
\frac{\hat P_D~{\bf p}_n(m)}
{D_{1n}},
&
\begin{aligned}
B_n &= m,\\
X_n &= 1,
\end{aligned}
\\[3ex]
\displaystyle
\frac{\hat P_{FA}~{\bf p}_n(m)}
{D_{2n}},
&
\begin{aligned}
B_n &= k,\\
k &\neq m,\ X_n=1.
\end{aligned}
\end{cases}
\label{eq:Q1Q2_combined}
\end{equation}

Where:
\begin{align*}
    D_{1n} = &\hat P_D~{\bf p}_n(m) +  \hat P_{FA}\left(1-{\bf p}_n(m)\right)
\end{align*}
\begin{align*}
    D_{2n} = &\hat P_D~{\bf p}_n(k) +  \hat P_{FA}\left(1-{\bf p}_n(k)\right)
\end{align*}

\begin{equation}
P[A=m]=
\begin{cases}
\displaystyle
\frac{(1-\hat P_D)~{\bf p}_n(m)}
{D_{3n}},
&
\begin{aligned}
B_n &= m,\\
X_n &= 0,
\end{aligned}
\\[3ex]
\displaystyle
\frac{(1-\hat P_{FA})~{\bf p}_n(m)}
{D_{4n}},
&
\begin{aligned}
B_n &= k,\\
k &\neq m,\ X_n=0.
\end{aligned}
\end{cases}
\label{eq:Q3Q4_combined}
\end{equation}

Where:
\begin{align*}
    D_{3n} = (1-\hat P_D)~{\bf p}_n(m)+ (1-\hat P_{FA})\left(1-{\bf p}_n(m)\right)
\end{align*}
\begin{align*}
    D_{4n} = &(1-\hat P_D)~{\bf p}_n(k)+ (1-\hat P_{FA})\left(1-{\bf p}_n(k)\right)
\end{align*}

\section{Expected Conditional Entropy}\label{Infotaxis}

\par This section presents the detailed formulation of the expected conditional entropy term $\mathbb{E} \left[ H\left( A \mid X_{1:n-1}, B_{1:n-1}, B_n = m \right) \right]$, which is used in the Infotaxis search strategy to compute the expected mutual information gain at each iteration. As shown in Equation~\eqref{eq:CI}, this expected conditional entropy is expressed as the sum of two terms, conditioned on the two possible outcomes of the current measurement: $X_n = 0$ (no detection) and $X_n = 1$ (detection). Each term consists of a conditional entropy and the probability of the corresponding outcome.

\begin{multline}
\mathbb{E}\!\left[
H(A\mid X_{1:n-1},B_{1:n-1},B_n=m)
\right]
\\
=
H(A\mid X_{1:n-1},B_{1:n-1},B_n=m,X_n=0)
\\
\times
P(X_n=0\mid X_{1:n-1},B_{1:n-1},B_n=m)
\\
+
H(A\mid X_{1:n-1},B_{1:n-1},B_n=m,X_n=1)
\\
\times
P(X_n=1\mid X_{1:n-1},B_{1:n-1},B_n=m).
\label{eq:CI}
\end{multline}

\par In the first case, where no detection is observed ($X_n = 0$), the contribution to the expected conditional entropy consists of: (i) the conditional entropy of the target location $A$, given the previous measurements $X_{1:n-1}$, the previous search locations $B_{1:n-1}$, and assuming that the current measurement at location $B_n = m$ results in $X_n = 0$, as defined in Equation~\eqref{eq:CI0}; and (ii) the probability of not observing a detection at iteration $n$, conditioned on the previous measurements $X_{1:n-1}$, the previous search locations $B_{1:n-1}$, and the current measurement location $B_n = m$, as shown in Equation~\eqref{eq:CP0}. 
The probabilities in Equation~\eqref{eq:CI0} are obtained by applying the BUF to the current state vector ${\bf p}_n$ under the assumption that $X_n = 0$ for $B_n = m$.

\begin{equation}
\begin{aligned}
H(&A \mid X_{1:n-1},B_{1:n-1},B_n=m,X_n=0)
\\
={}&
-\sum_{i=1}^{M}
P\!\left(
A=i \mid X_{1:n-1},B_{1:n-1},B_n=m,X_n=0
\right)
\\
&\times
\log_2
P\!\left(
A=i \mid X_{1:n-1},B_{1:n-1},B_n=m,X_n=0
\right).
\end{aligned}
\label{eq:CI0}
\end{equation}

{\small
\begin{equation}
\begin{split}
P\left( X_n = 0 \mid X_{1:n-1}, B_{1:n-1}, B_n = m \right) 
= (1 - \hat P_D) \cdot {\bf p}_n(m) \\
+ (1 - \hat P_{FA}) \cdot (1 - {\bf p}_n(m))
\label{eq:CP0}
\end{split}
\end{equation}
}

\par In the second case, where a detection is observed ($X_n = 1$), the contribution to the expected conditional entropy consists of:  
(i) the conditional entropy of the target location $A$, given the previous measurements $X_{1:n-1}$, previous search locations $B_{1:n-1}$, and assuming the current measurement at $B_n = m$ results in $X_n = 1$, as defined in Equation~\eqref{eq:CI1}; and (ii) the probability of observing a detection at iteration $n$, conditioned on the previous measurements $X_{1:n-1}$, the previous search locations $B_{1:n-1}$, and the current measurement location $B_n = m$, as shown in Equation~\eqref{eq:CP1}. The probabilities in Equation~\eqref{eq:CI1} are obtained by applying the BUF to the current state vector ${\bf p}_n$ under the assumption that $X_n = 1$ for $B_n = m$.

\begin{equation}
\begin{aligned}
H(&A \mid X_{1:n-1},B_{1:n-1},B_n=m,X_n=1)
\\
={}&
-\sum_{i=1}^{M}
P\!\left(
A=i \mid X_{1:n-1},B_{1:n-1},B_n=m,X_n=1
\right)
\\
&\times
\log_2
P\!\left(
A=i \mid X_{1:n-1},B_{1:n-1},B_n=m,X_n=1
\right).
\end{aligned}
\label{eq:CI1}
\end{equation}

{\small
\begin{equation}
\begin{split}
P\left( X_n = 1 \mid X_{1:n-1}, B_{1:n-1}, B_n = m \right) 
= \hat P_D \cdot {\bf p}_n(m) \\
+ \hat P_{FA} \cdot (1 - {\bf p}_n(m))
\label{eq:CP1}
\end{split}
\end{equation}
}

\section*{Supplementary Material}
A demonstration video of the experimental setup is provided in the supplementary material (Video S1).

\raggedbottom
\begin{IEEEbiography}[{\includegraphics[width=1in,height=1.25in,clip,keepaspectratio]{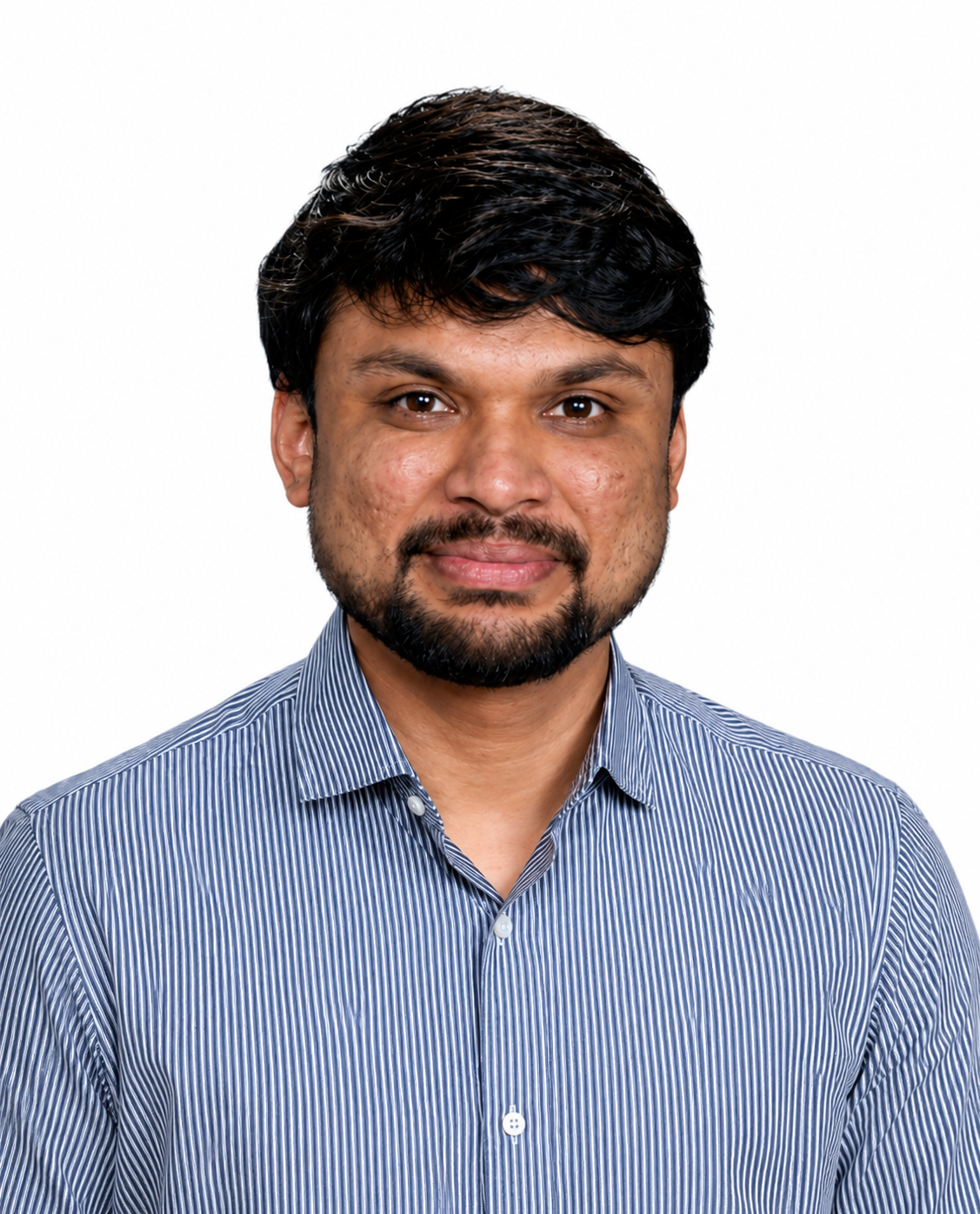}}]{Muhammad Mudassir Jawaid} was born in Karachi, Sindh, Pakistan in 1996. He received the B.E. degree with distinction in Electronic Engineering from Hamdard University, Karachi, Sindh, Pakistan, in 2017. He received the first M.S. degree with distinction in Electrical (Control) Engineering from the National University of Sciences and Technology (NUST), Islamabad, Pakistan, and a second M.S. degree in Electrical Engineering from the University of Massachusetts Dartmouth, Dartmouth, Massachusetts, USA. His graduate studies at the University of Massachusetts Dartmouth were supported by the Office of Naval Research (ONR) Multidisciplinary University Research Initiative (MURI). He is currently pursuing the Ph.D. degree in Interdisciplinary Engineering at Kennesaw State University, Marietta, Georgia, USA. His current research interests include intelligent robotic systems, artificial intelligence, unmanned underwater vehicles, and wearable robotics.
\end{IEEEbiography}
\raggedbottom

\begin{IEEEbiography}[{\includegraphics[width=1in,height=1.25in,clip,keepaspectratio]{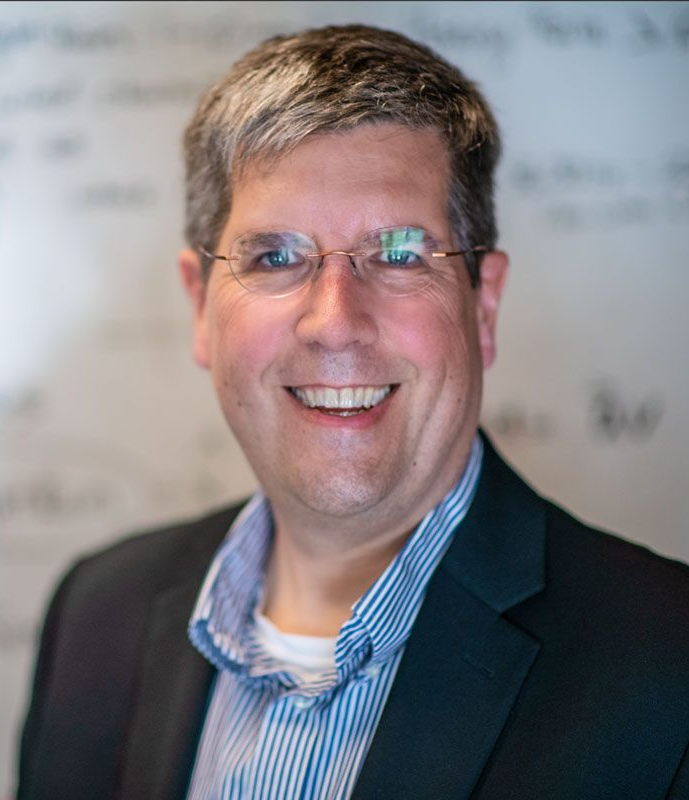}}]{JOHN R. BUCK} (Senior Member, IEEE) received
the Ph.D. degree in oceanographic engineering
from the MIT/WHOI Joint Program, in 1996.
He is currently a Chancellor Professor of electrical
and computer engineering with the University of
Massachusetts Dartmouth. He is a fellow of the
Acoustical Society of America. 
\end{IEEEbiography}

\raggedbottom
\begin{IEEEbiography}[{\includegraphics[width=1in,height=1.25in,clip,keepaspectratio]{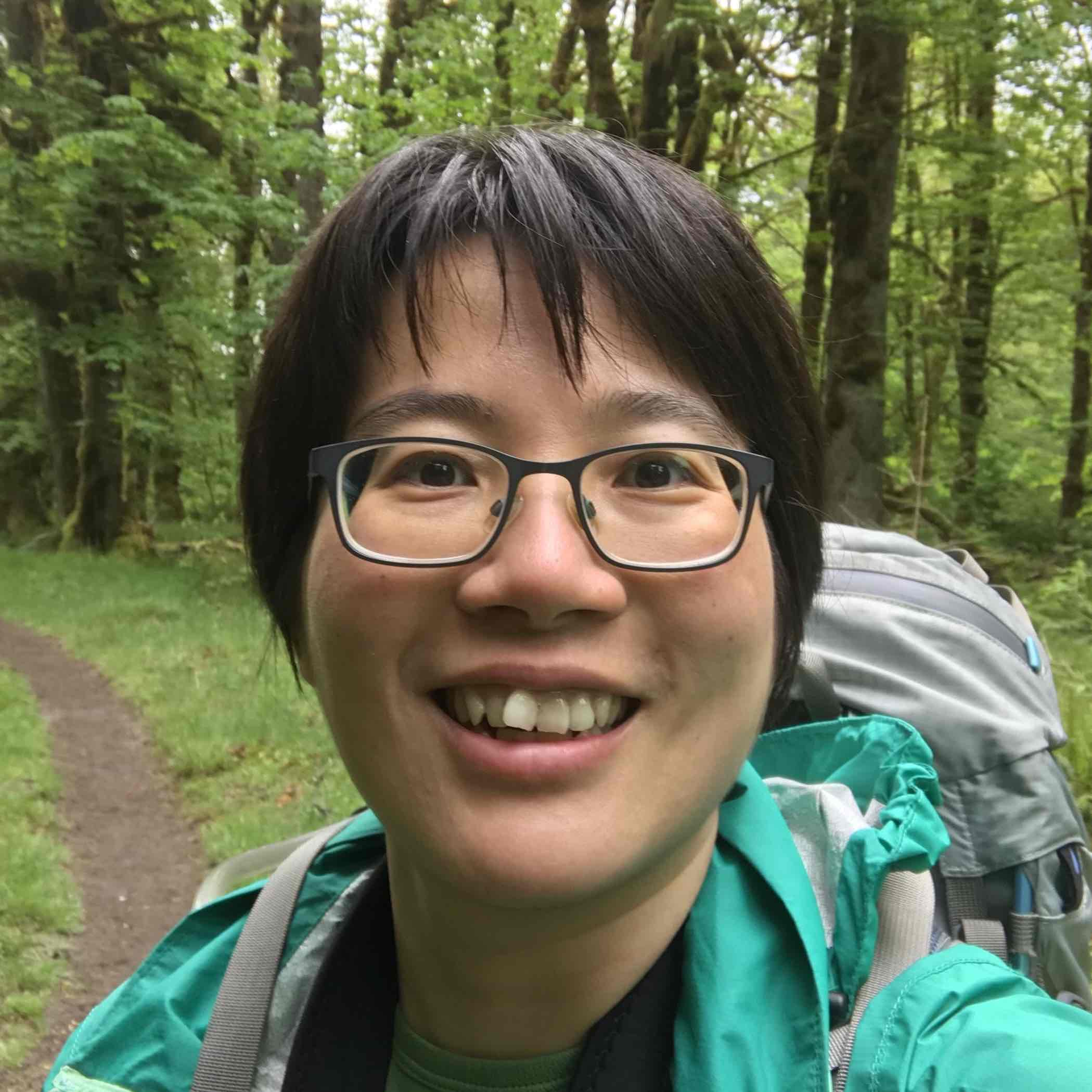}}]{Wu-Jung Lee} received dual B.S. degrees in Electrical Engineering and Life Science (with Zoology focus) from National Taiwan University, Taipei, Taiwan, in 2005 and the Ph.D. degree in from the Massachusetts Institute of Technology/Woods Hole Oceanographic Institution (MIT/WHOI) Joint Program in Oceanography, Boston/Woods Hole, MA, USA, in 2013. She is currently a Principal Oceanographer at the Applied Physics Laboratory, University of Washington, Seattle, WA, USA. Prior to joining APL, she was a F. V. Hunt Postdoctoral Fellow of the Acoustical Society of America at Johns Hopkins University. Her research lies at the intersection of physics, engineering, and biology. She develops analytical methods, models, and interpretation frameworks to extract biological information from ocean acoustic data. She is also an active contributor to open-source scientific software and a passionate advocate for broadening access to education in ocean acoustics and data science.
\end{IEEEbiography}

\end{document}